\documentclass[pdflatex,sn-nature]{sn-jnl}%

\usepackage{graphicx}%
\usepackage{multirow}%
\usepackage{amsmath,amssymb,amsfonts}%
\usepackage{amsthm}%
\usepackage{mathrsfs}%
\usepackage[title]{appendix}%
\usepackage{xcolor}%
\usepackage{textcomp}%
\usepackage{manyfoot}%
\usepackage{booktabs}%
\usepackage{algorithm}%
\usepackage{algorithmicx}%
\usepackage{algpseudocode}%
\usepackage{listings}%
\usepackage{makecell}
\usepackage[justification=centering]{caption}
\usepackage[utf8]{inputenc}
\usepackage[T1]{fontenc}

\theoremstyle{thmstyleone}%

\theoremstyle{thmstyletwo}%

\theoremstyle{thmstylethree}%

\begin{document}

\title[Article Title]{Physics informed Noise Priors for Conditional Generation of Turbulent Flow Fields}

\author[1,2]{\fnm{Yixuan} \sur{Tong}}\email{tongyixuan@bit.edu.cn}
\author[1,2]{\fnm{Dong} \sur{Xu}}\email{3220215022@bit.edu.cn}
\author[3,4]{\fnm{Andrea} \sur{Mazzino}}\email{andrea.mazzino@unige.it}
\author[5]{\fnm{Jinhan} \sur{Xie}}\email{jinhanxie@pku.edu.cn}
\author[6]{\fnm{Wanxiu} \sur{Teng}}\email{tengwanxiu@crrcgc.cc}
\author[7]{\fnm{Hui} \sur{Li}}\email{lihui@hit.edu.cn}
\author*[8,6]{\fnm{Xuerui} \sur{Mao}}\email{xmao@bit.edu.cn}
\affil[1]{\orgdiv{School of Mechatronical Engineering}, \orgname{Beijing Institute of Technology}, \orgaddress{ \city{Beijing}, \postcode{100081},  \country{China}}}

\affil[2]{\orgdiv{School of Interdisciplinary Science}, \orgname{Beijing Institute of Technology}, \orgaddress{ \city{Beijing}, \postcode{100081},  \country{China}}}

\affil[3]{\orgdiv{Department of Civil, Chemical and Environmental Engineering}, \orgname{University of Genova}, \orgaddress{\street{Via Montallegro 1}, \city{Genova}, \postcode{16145},  \country{Italy}}}
	
\affil[4]{\orgdiv{INFN}, \orgname{Genova Section}, \orgaddress{\street{Via Dodecaneso 33}, \city{Genova}, \postcode{16146},  \country{Italy}}}

\affil[5]{\orgdiv{Department of Mechanics and Engineering Science, College of Engineering}, \orgname{Peking University}, \orgaddress{\city{Beijing}, \postcode{100871}, \country{China}}}

\affil[6]{\orgdiv{National Railway Innovation Centre for Performances in Extreme Environments}, \orgname{CRRC Changchun Railway Vehicles Co., Ltd.}, \orgaddress{ \city{Changchun}, \postcode{130062},  \country{China}}}

\affil[7]{\orgdiv{Faculty of Computing}, \orgname{Harbin Institute of Technology}, \orgaddress{ \city{Harbin}, \postcode{150001},  \country{China}}}

\affil[8]{\orgname{Beijing Institute of Technology (Zhuhai)}, \orgaddress{ \city{Zhuhai}, \postcode{519088},  \country{China}}}

\abstract{Diffusion models have become a leading generative framework for high-fidelity image synthesis. Extending these models to scientific computing (e.g., generation of turbulent and geophysical flow-like fields) presents substantial challenges. Unlike natural images, turbulence obeys strict statistical laws and multiscale physical constraints. Conventional isotropic Gaussian white noise is spatially uncorrelated and has a flat per-mode power spectrum, requiring the denoising network to recover complex multiscale correlations from a structureless state and placing a burden on the denoising process. To overcome these limitations, the Kolmogorov-Spectral Adapted Diffusion (KSA-Diff) model is proposed, introducing a physics informed prior containing  the critical spectral information of the target flow into the noise space and consequently embeding physically motivated multiscale spectral structure into the time-varying corruption process to guide conditional generation. Flow-field super resolution and sparse construction across four datasets---two numerical simulations (Kolmogorov flow and channel flow) and two real-world observational datasets (typhoon thermal-infrared imagery and sea surface current speed fields) show that the physics informed noise outperforms Gaussian and blue noise baselines in MSE (up to 87.52\%), radial spectral fidelity (up to 92.59\%), and probability density function tracking (up to 26.26\%).}


\maketitle

\section{Introduction}\label{sec1}

Dynamical systems in geophysics, engineering, and climate science exhibit multiscale structures: coherent motions span orders of magnitude in space and time, and cross-scale coupling governs macroscopic quantities such as energy transport, mixing, and dissipation~\cite{kolmogorov1991local}. Turbulence is a canonical example of such multiscale dynamical systems, in which the energy cascade transfers kinetic energy from large-scale vortices to progressively finer eddies until viscous dissipation dominates, generating spatial correlations and intermittency~\cite{ishihara2009dns}. Numerically, direct numerical simulation (DNS) must resolve motions down to the Kolmogorov dissipation scale, and the associated computational cost grows rapidly with Reynolds number, placing high-fidelity simulation beyond reach for many real-world flows~\cite{moin1998dns}. In observation, remote-sensing and in situ measurements are inherently sparse or coarsened by instrumental constraints, leaving fine-scale dynamics unresolved. Recovering high-fidelity flow structure from coarse or incomplete data is therefore a shared challenge for fluid mechanics and geophysical data assimilation~\cite{vinuesa2022,brunton2020mlfluid,fukami2023survey}.

Machine learning has recently emerged as a powerful surrogate for turbulent flow generation, and has been extensively used in super-resolution, reconstruction, and reduced-order modeling~\cite{brunton2020mlfluid,duraisamy2019turbulence,vinuesa2022,kochkov2021mlcfd}. Classical interpolation methods, such as linear and bicubic ones, are computationally efficient but tend to produce smooth, spectrally deficient outputs and cannot recover physically meaningful high-frequency structures from under-resolved observations~\cite{keys1981cubic,yang2010sparse,wang2021srsurvey,fukami2019,fukami2023survey}. Early deep learning approaches adapted deterministic architectures---including shallow fully connected networks~\cite{erichson2020}, convolutional neural networks (CNNs)~\cite{dong2014,shi2016espcn,fukami2019}, deep residual and attention-based networks~\cite{kim2016,lim2017edsr,zhang2018,zhang2018rcan}, and multiscale CNNs~\cite{fukami2021spatiotemporal,liu2020}---to map coarse flow variables to finer representations. Related advances in neural operators and graph-based simulators have further demonstrated the potential of learned surrogates for complex physical systems and partial differential equations (PDEs)~\cite{li2021fno,sanchezgonzalez2020gns,kochkov2021mlcfd}. These methods enabled the reconstruction of wake flows~\cite{obiols2021}, turbulent statistics~\cite{liu2020,fukami2021spatiotemporal}, and related physical quantities, while physics-based loss functions and physics-informed learning have been introduced to improve structural fidelity and physical consistency~\cite{bode2019pof,raissi2019pinn,karniadakis2021}. However, deterministic models often struggle to synthesize the intermittent and stochastic fine-scale structures characteristic of turbulence.

Rather than producing a single deterministic estimate, generative models learn the conditional distribution of turbulent velocity fields, enabling the synthesis of multiple physically plausible flow realizations that capture the intrinsic variability and uncertainty of turbulent flows. Generative adversarial networks (GANs)~\cite{goodfellow2014gan,ledig2017,wang2018esrgan,
	isola2017pix2pix} have been among the first such generative frameworks 
explored for turbulence super-resolution and flow-field reconstruction. Existing studies have applied GAN-based models to generate high-resolution turbulent velocity fields~\cite{deng2019gan}, reconstruct small-scale vorticity in isotropic turbulence~\cite{yousif2022gan}, recover wall-bounded and reactive-flow structures~\cite{guemes2021,bode2021piesrgan}, infer fields from sparse or randomly seeded measurements~\cite{guemes2022raseedgan}, and reconstruct rotating or geophysical turbulence with improved statistical fidelity~\cite{kim2021unsupervised,li2023rotatinggan}. Although GANs can produce visually sharp gradients and fine-scale structures, their adversarial training can be unstable and susceptible to mode collapse, which limits their reliability for high-fidelity scientific modeling~\cite{arjovsky2017wgan,dhariwal2021}.

Diffusion models~\cite{sohl2015deep,ho2020,song2021sde,nichol2021improved,karras2022edm} have more recently achieved state-of-the-art performance in image generation and restoration, including image super-resolution and high-resolution synthesis~\cite{saharia2023sr3,rombach2022ldm,dhariwal2021}. Diffusion models generate samples by learning to reverse a gradual noising process, transforming random noise into data through a sequence of learned denoising steps without relying on adversarial training. These properties position diffusion models as a promising framework for turbulent-flow reconstruction, where the target fields are stochastic, multiscale, and statistically constrained. Recent studies have demonstrated the ability of diffusion-based models to reconstruct high-fidelity flow fields from low-fidelity or sparse measurements~\cite{shu2023}, reconstruct and predict spatiotemporal dynamics from sparse sensors~\cite{li2024nature}, perform zero-shot spatiotemporal reconstruction in complex 3D domains~\cite{du2024}, recover 3D swirling flame structures~\cite{huang2024}, and restore high-wavenumber spectral content in Kolmogorov flow and related turbulent systems~\cite{sardar2024}. These advances suggest that diffusion models provide a promising generative framework for scientific data reconstruction, particularly when uncertainty, intermittency, and scale interactions are critical.

Despite these advances, an important mismatch remains between standard diffusion priors and the statistical structure of turbulent flows. Most diffusion models for scientific data still use isotropic Gaussian white noise as both the corruption distribution in the forward process and the generative prior in the reverse process~\cite{ho2020,nichol2021improved,karras2022edm}. This prior is spatially uncorrelated and thus poorly matched to physical fields characterized by coherent structures spanning multiple spatial scales. Turbulent velocity fields exhibit two characteristic statistical properties that Gaussian noise does not encode: spatial correlations organized by an energy cascade across wavenumbers, and an energy spectrum that follows the Kolmogorov $k^{-5/3}$ scaling in the inertial subrange~\cite{kolmogorov1991local}. Using spectrally mismatched noise throughout the corruption process requires the network to recover the target multiscale energy distribution during denoising, increasing the denoising burden and potentially degrading spectral and structural fidelity. Studies of alternative diffusion priors and noise processes, including Gamma and mixture Gaussian priors~\cite{nachmani2021}, learned adaptive noise~\cite{sahoo2024}, optimized Gaussian noise selection~\cite{qi2024}, information-theoretic Poisson diffusion~\cite{bhattacharya2025}, jump-diffusion models~\cite{baule2026}, and time-varying blue noise~\cite{huang2024blue}, further suggest that the choice of noise distribution can substantially affect generative performance in domain-specific settings. A noise prior incorporating key physical spectral characteristics may provide a useful inductive bias for physical-field reconstruction.

Physical inductive biases have generally been incorporated into scientific machine learning models through two strategies. The first enforces deterministic PDEs, such as the Navier--Stokes equations, using physics-informed loss functions or conditioning mechanisms~\cite{raissi2019pinn,karniadakis2021,shu2023}. Although effective in some settings, such constraints can introduce substantial computational overhead and gradient-related training instabilities, particularly when the governing operators are stiff, multiscale, or only partially known~\cite{krishnapriyan2021}. The second strategy embeds physical inductive biases directly into the model architecture or generative prior, rather than enforcing the governing equations through explicit PDE-residual losses~\cite{li2021fno,sardar2024}. This latter approach offers a computationally efficient route for constraining the generative manifold while preserving the flexibility of data-driven learning.

Following this approach, a physics-informed stochastic prior is introduced, in which the canonical Kolmogorov $k^{-5/3}$ inertial-range scaling is identified and encoded into the multiscale structure of the noise as a general physical law of turbulence. Dataset-specific spectral adaptation is further introduced for systems whose spectral characteristics deviate from this canonical scaling. The Kolmogorov-Spectral Adapted Diffusion (KSA-Diff) is developed as a diffusion framework driven by this physically structured KSA noise. The main contributions are summarized as follows:

\begin{itemize}
	\item \textbf{Physics-informed noise-prior design.} 
	Stochastic priors are systematically examined in both the value and frequency domains, suggesting that an effective prior for physical-field reconstruction should retain Gaussian-like marginal statistics while incorporating physically grounded spectral structure. Based on this finding, KSA noise is constructed as a multiscale OpenSimplex-based prior by encoding the canonical Kolmogorov $k^{-5/3}$ scaling into its spectral structure as a physics-informed inductive bias.

	\item \textbf{Spectral filtering for extended physical regimes.} Analysis reveals a spectral bottleneck in standard basis-function noise. A frequency-domain transfer function is therefore introduced to adapt KSA-Diff to regimes with steeper spectral slopes, such as geostrophic turbulence with an approximate $-3$ scaling. This spectral adaptation yields an additional 15\% reduction in mean squared error (MSE) in the evaluated setting.
	
	\item \textbf{Comprehensive multi-domain evaluation.} KSA-Diff is evaluated on four physically distinct datasets: Kolmogorov flow, turbulent channel flow, typhoon thermal-infrared satellite imagery, and sea surface currents. Across these datasets, KSA-Diff consistently improves reconstruction accuracy, radial spectral fidelity, and statistical agreement compared with Gaussian and blue-noise baselines.
	
\end{itemize}

Beyond turbulence super resolution and sparse construction, these results demonstrate that the diffusion prior itself is an effective mechanism for introducing spectral inductive biases into generative models for physical-field reconstruction. More broadly, this formulation provides a general strategy for adapting diffusion models to physical-field reconstruction problems in which characteristic multiscale spectral structure is known or can be estimated from data.

\begin{figure}[!htbp]
	\centering
	\includegraphics[width=\linewidth]{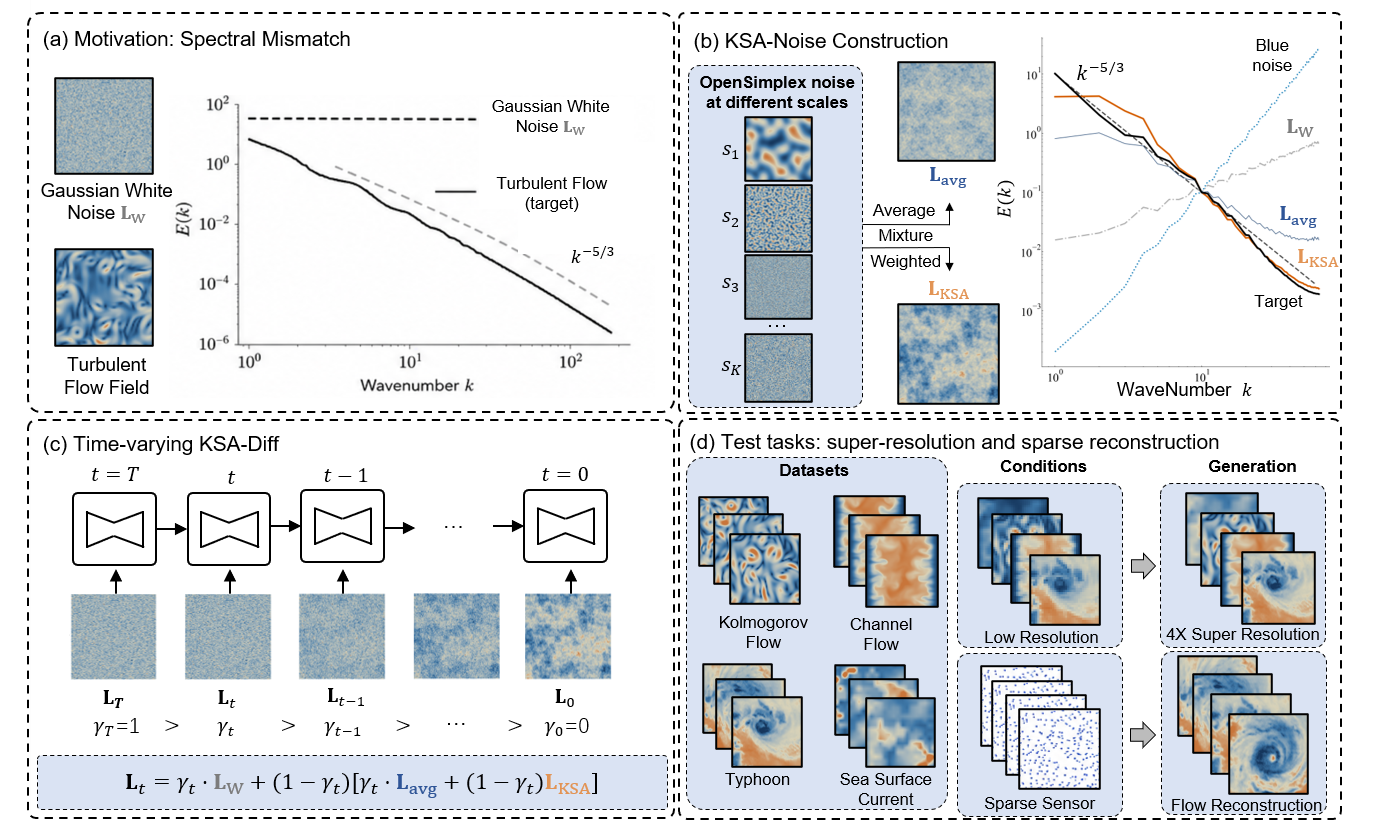}
	\caption{\textbf{Overview of KSA-Diff for spectrally informed physical-field reconstruction.}
		\textbf{(a) Motivation: spectral mismatch.}
		Spectral comparison between Gaussian white noise and Kolmogorov turbulence.
		\textbf{(b) KSA noise construction.}
		Construction of average-mixed and KSA noise from multiscale OpenSimplex components.
		\textbf{(c) Time-varying KSA-Diff.}
		Time-dependent noise scheduling during diffusion.
		\textbf{(d) Test tasks.}
		KSA-Diff is evaluated on flow-field super resolution and sparse construction tasks across Kolmogorov flow, channel flow, typhoon, and sea surface current datasets.
	}
	\label{fig_ksa_validation}
\end{figure}

\section{Results}\label{sec2}

\subsection{Overview of the KSA-Diff framework}\label{subsec2.1}

The central motivation of KSA-Diff is illustrated in Fig.~\ref{fig_ksa_validation}a: conventional diffusion models adopt isotropic Gaussian noise as the generative prior, whose energy spectrum $E(k)$ is fundamentally misaligned with the Kolmogorov scaling that governs real turbulent flows, where $k$ denotes the radial wavenumber.
This spectral mismatch forces the denoising network to recover the target energy distribution across scales during denoising, imposing an additional learning burden. KSA-Diff addresses this gap by introducing spectrally structured noise into the diffusion trajectory, allowing the noise evolution process itself to provide an implicit physical inductive bias that guides the denoising process toward physically plausible flow structures.

The construction of KSA noise is depicted in Fig.~\ref{fig_ksa_validation}b. 
Rather than relying on a single-scale stochastic basis, KSA noise is synthesized 
from $K$ independent OpenSimplex (OSX) noise fields generated over a geometric 
progression of spatial scales $s_j$. The equally weighted combination of these multiscale components is referred to as average-mixed noise 
$\mathbf{L}_{\mathrm{avg}}$, whereas the scale-weighted combination is referred to as KSA noise $\mathbf{L}_{\mathrm{KSA}}$. For the latter, each OSX layer is assigned a scale-dependent 
amplitude weight $\omega_j \propto s_j^{-1}$, so that the contribution of each 
layer decreases with its spatial scale. This weighting is adopted empirically, with the aim of reshaping the radial power spectrum toward the characteristic Kolmogorov $k^{-5/3}$ scaling. As shown in 
Fig.~\ref{fig_ksa_validation}b, $\mathbf{L}_{\mathrm{avg}}$ and 
$\mathbf{L}_{\mathrm{KSA}}$ therefore represent the unweighted and spectrally 
adapted multiscale noise constructions, respectively.

As illustrated in Fig.~\ref{fig_ksa_validation}c, the core generative logic of KSA-Diff is encapsulated in the following unified diffusion state equation:

\begin{equation}
	\mathbf{L}_t
	=
	\gamma_t\mathbf{L}_{\mathrm{w}}
	+
	(1-\gamma_t)
	\bigl[
	\gamma_t\mathbf{L}_{\mathrm{avg}}
	+
	(1-\gamma_t)\mathbf{L}_{\mathrm{KSA}}
	\bigr],
	\label{eq:scheduling_expanded}
\end{equation}
where $\gamma_t \in [0,1]$ is the time-varying mixing coefficient, with 
$\gamma_t \to 1$ at early steps (large $t$) and $\gamma_t \to 0$ as denoising 
completes (small $t$). This expanded form clarifies the two-level interpolation 
structure: the outer level blends Gaussian white noise $\mathbf{L}_{\mathrm{w}}$ with structured physical priors, while the inner level progressively transfers 
weight from the unweighted $\mathbf{L}_{\mathrm{avg}}$ toward the Kolmogorov-spectral 
prior $\mathbf{L}_{\mathrm{KSA}}$. This dual-scheduling approach allows the model to capture 
large-scale disturbances at high noise levels while progressively enforcing the 
Kolmogorov $k^{-5/3}$ energy distribution as the flow field is 
reconstructed, ensuring that the reconstructed fields remain physically grounded 
across all resolved scales.

The performance of the proposed KSA-Diff framework is evaluated across two complementary tasks as shown in Fig.~\ref{fig_ksa_validation}d: $4\times$ super resolution (SR) and sparse-observation construction. The SR task is conducted across four distinct fluid datasets: two numerical simulations (Kolmogorov flow and channel flow at $Re_{\tau}=180$) and two real-world observational datasets (typhoon thermal-infrared imagery and sea surface current speed fields). The sparse construction task, performed on the typhoon dataset under a $10\%$ sampling ratio, further examines the generalizability of the proposed framework to more severely underdetermined inverse problems. In both settings, KSA-Diff is compared against two established diffusion baselines driven by Gaussian noise and blue noise; the latter is characterized by enhanced high-frequency content and suppressed low-frequency content.

\subsection{Super-resolution performance across flow regimes}\label{subsec2.2}
\begin{figure}[!htbp]
	\centering
	\includegraphics[width=\textwidth]{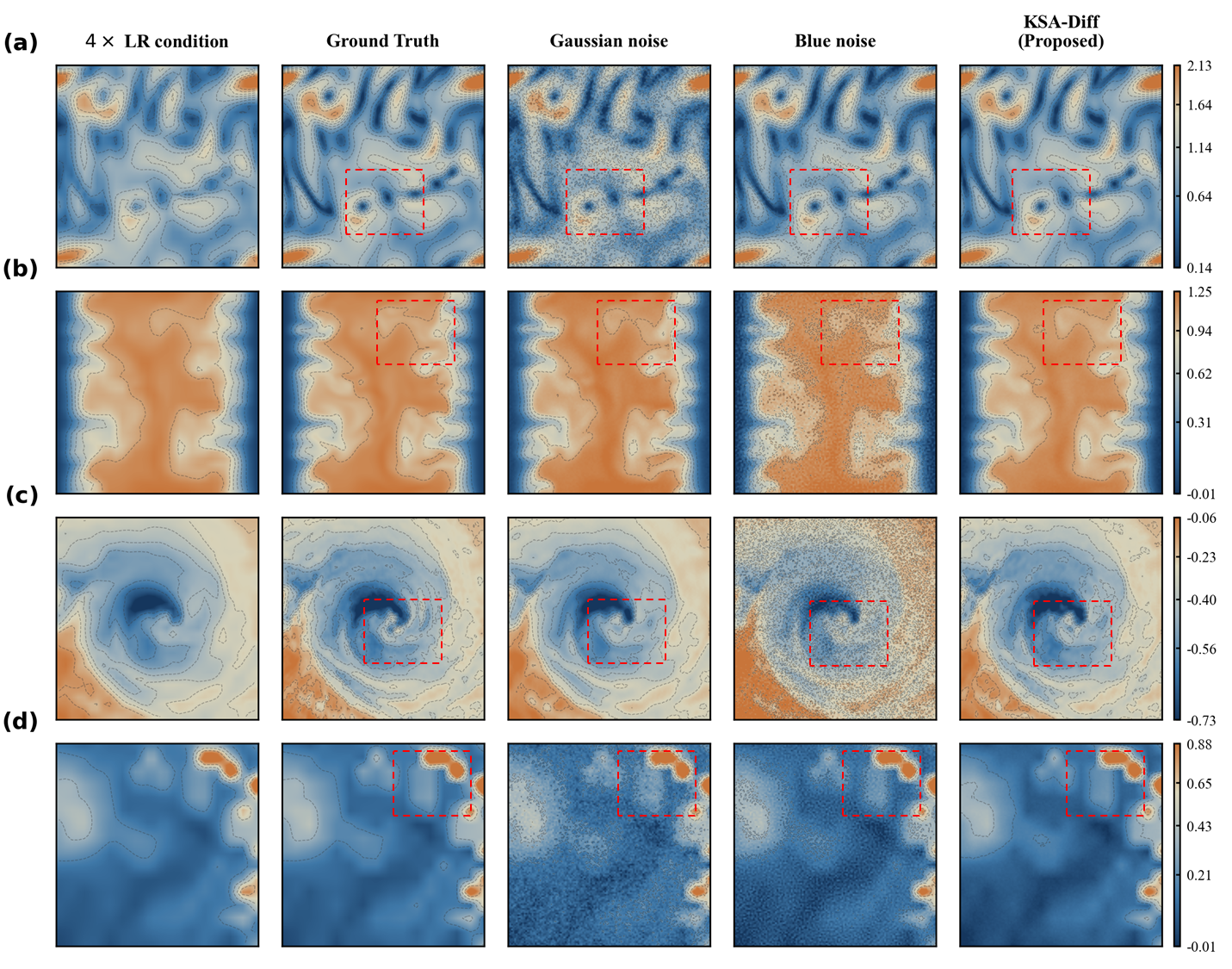}
	\captionsetup{justification=raggedright, singlelinecheck=false}
	\caption{\textbf{Qualitative comparison for $4\times$ flow-field super-resolution.}
		Rows \textbf{(a)--(d)} show Kolmogorov flow, channel flow, typhoon
		infrared imagery, and sea surface current speed fields, respectively.
		Columns show the low-resolution condition, ground truth, and
		reconstructions using Gaussian noise, blue noise, and KSA-Diff.
		A power-law normalization ($\beta=0.75$) and isocontours are applied
		consistently within each row.}
	\label{fig_SR}
\end{figure}

As illustrated in Fig.~\ref{fig_SR}, KSA-Diff demonstrates superior qualitative
fidelity across all four evaluated datasets. The datasets were selected to span
a broad range of physical regimes and data modalities: two numerical simulations
(Kolmogorov flow and channel flow at $Re_{\tau}=180$) provide ground-truth
velocity fields with well-characterized turbulent statistics and known inertial-range
scaling, while two real-world observational datasets (typhoon thermal-infrared
imagery and sea surface current speed fields) introduce the additional complexity of
instrument noise, irregular sampling, and geophysical multiscale variability.
Together, they probe the generalization of KSA-Diff from canonical turbulence
to observational fields in which fine-scale coherent structures must be recovered
under realistic measurement constraints.

Across all four datasets, the two baselines exhibit distinct failure modes.
Blue noise consistently introduces pervasive high-frequency speckle artifacts
that disrupt coherent flow structures. Gaussian noise, while avoiding the most
severe speckle contamination, produces inconsistent reconstructions that are
over-smoothed in some regions yet contaminated by residual high-frequency
artifacts in others, failing to preserve the correct multiscale organization
of the flow. KSA-Diff avoids both failure modes across all evaluated regimes,
recovering coherent large-scale flow organization and fine-scale structural
details with fidelity closely matching the ground truth (GT).

\begin{sidewaystable*}[htbp]
	\centering
	\small
	\caption{\textbf{Quantitative comparison across different noise priors.}
		Results are 
		reported as the mean and standard deviation (STD) over the test samples. 
		Lower values are better for root mean square error (RMSE), gradient norm, $H^1$ norm, log-spectral distance (LSD) and increment skewness error (ISE), 
		while higher values are better for structural similarity index (SSIM).}
	\label{tab:comparison}
	\setlength{\tabcolsep}{4pt}
	\begin{tabular}{@{}lccccccc@{}}
		\toprule
		Dataset & Noise Type & RMSE & Gradient Norm & H$^1$ Norm & SSIM & LSD & ISE\\
		\midrule
		
		\multirow{4}{*}{\makecell{Kolmogorov \\ Flow}} 
		& Gaussian Noise
		& $0.058\pm0.030$
		& $6.872\pm4.040$
		& $10.167\pm5.567$
		& $0.951\pm0.056$
		& $0.451\pm0.305$
		& $0.016\pm0.011$ \\ \cmidrule{2-8}
		
		& Blue Noise
		& $0.062\pm0.013$
		& $6.423\pm1.639$
		& $10.193\pm2.271$
		& $0.962\pm0.016$
		& $0.464\pm0.173$
		& $0.015\pm0.009$ \\ \cmidrule{2-8}
		
		& \makecell{Single-Scale \\ OSX Noise}
		& $0.090\pm0.032$
		& $10.764\pm4.449$
		& $15.747\pm6.044$
		& $0.900\pm0.077$
		& $0.691\pm0.325$
		& $0.020\pm0.012$ \\ \cmidrule{2-8}
		
		& KSA Noise
		& $\mathbf{0.038\pm0.013}$
		& $\mathbf{3.803\pm1.435}$
		& $\mathbf{6.229\pm2.217}$
		& $\mathbf{0.985\pm0.010}$
		& $\mathbf{0.092\pm0.032}$
		& $\mathbf{0.012\pm0.007}$\\
		\midrule
		
		\multirow{4}{*}{\makecell{Channel \\ Flow}} 
		& Gaussian Noise & $0.081\pm0.048$ & $10.335\pm6.495$ & $14.630\pm8.938$ & $0.556\pm0.228$ & $1.639\pm0.490$ & $0.046\pm0.033$ \\ \cmidrule{2-8} 
		& Blue Noise & $0.039\pm0.020$ & $4.536\pm2.831$ & $6.791\pm3.730$ & $0.793\pm0.156$ & $1.094\pm0.354$ & $0.030\pm0.026$ \\ \cmidrule{2-8} 
		& \makecell{Single-Scale \\ OSX Noise} & $0.049\pm0.028$ & $5.928\pm3.775$ & $8.659\pm5.143$ & $0.724\pm0.194$ & $1.256\pm0.437$ & $0.033\pm0.025$ \\ \cmidrule{2-8} 
		& \makecell{KSA Noise}
		& $\mathbf{0.035\pm0.007}$
		& $\mathbf{1.359\pm0.172}$
		& $\mathbf{4.684\pm0.904}$
		& $\mathbf{0.967\pm0.009}$
		& $\mathbf{0.264\pm0.159}$
		& $\mathbf{0.023\pm0.014}$\\
		\midrule
		
		\multirow{4}{*}{Typhoon} 
		& Gaussian Noise & $0.067\pm0.045$ & $8.576\pm5.960$ & $12.142\pm8.251$ & $0.449\pm0.254$ & $0.741\pm0.440$ & $0.117\pm0.109$ \\ \cmidrule{2-8} 
		& Blue Noise & $0.056\pm0.019$ & $4.982\pm3.164$ & $8.823\pm3.792$ & $0.612\pm0.221$ & $0.436\pm0.292$ & $0.104\pm0.109$ \\ \cmidrule{2-8} 
		& \makecell{Single-Scale \\ OSX Noise} & $0.053\pm0.021$ & $6.484\pm2.954$ & $9.430\pm3.984$ & $0.491\pm0.209$ & $0.626\pm0.362$ & $0.118\pm0.120$ \\ \cmidrule{2-8}
		& KSA Noise
		& $\mathbf{0.030\pm0.006}$
		& $\mathbf{2.240\pm0.301}$
		& $\mathbf{4.491\pm0.725}$
		& $\mathbf{0.854\pm0.018}$
		& $\mathbf{0.055\pm0.020}$
		& $\mathbf{0.049\pm0.042}$\\
		\midrule
		
		\multirow{4}{*}{\makecell{Sea Surface \\ Currents}} 
		& Gaussian Noise & $0.055\pm0.043$ & $7.084\pm5.685$ & $9.984\pm7.905$ & $0.448\pm0.301$ & $0.774\pm0.520$ & $0.310\pm0.285$ \\ \cmidrule{2-8} 
		& Blue Noise & $0.046\pm0.013$ & $4.544\pm2.234$ & $7.498\pm2.638$ & $0.486\pm0.239$ & $0.537\pm0.268$ & $0.283\pm0.288$ \\ \cmidrule{2-8} 
		& \makecell{Single-Scale \\ OSX Noise} & $0.071\pm0.032$ & $7.581\pm4.975$ & $11.974\pm6.279$ & $0.361\pm0.283$ & $0.835\pm0.492$ & $0.315\pm0.285$ \\ \cmidrule{2-8} 
		& \makecell{KSA Noise} 
		& $\mathbf{0.037\pm0.005}$ 
		& $\mathbf{0.700\pm0.326}$ 
		& $\mathbf{4.786\pm0.602}$ 
		& $\mathbf{0.859\pm0.087}$ 
		& $\mathbf{0.069\pm0.061}$ 
		& $\mathbf{0.075\pm0.088}$\\
		\bottomrule
	\end{tabular}
\end{sidewaystable*}

Quantitative results summarized in Table~\ref{tab:comparison} show that KSA 
noise achieves the best overall mean performance across the evaluated metrics 
and datasets. The reported standard deviations further characterize the 
variability across test samples of each method. Although Gaussian and blue noise are widely used and effective in natural-image generation and restoration, their spectral characteristics are not well matched to turbulent flow fields. This mismatch limits their performance in flow-field reconstruction, as reflected by higher reconstruction errors and weaker spectral consistency. Single-scale OSX noise, lacking a multiscale hierarchy, performs poorly compared to KSA noise. Notably, KSA noise also achieves the lowest increment skewness error (ISE) across all datasets, indicating that it more accurately preserves the third-order statistical asymmetry of turbulent fields. Since ISE is sensitive to non-Gaussian intermittency, coherent high-gradient events, and extreme localized structures, this improvement demonstrates that KSA-Diff does not merely reduce point-wise reconstruction errors, but also better captures the high-order statistical signatures intrinsic to turbulent dynamics. KSA-Diff improves reconstruction across multiple scales, from large-scale structures to fine-scale details, while better preserving high-order statistical characteristics and spectral fidelity.

\begin{figure}[!htbp]%
	\includegraphics[width=\linewidth]{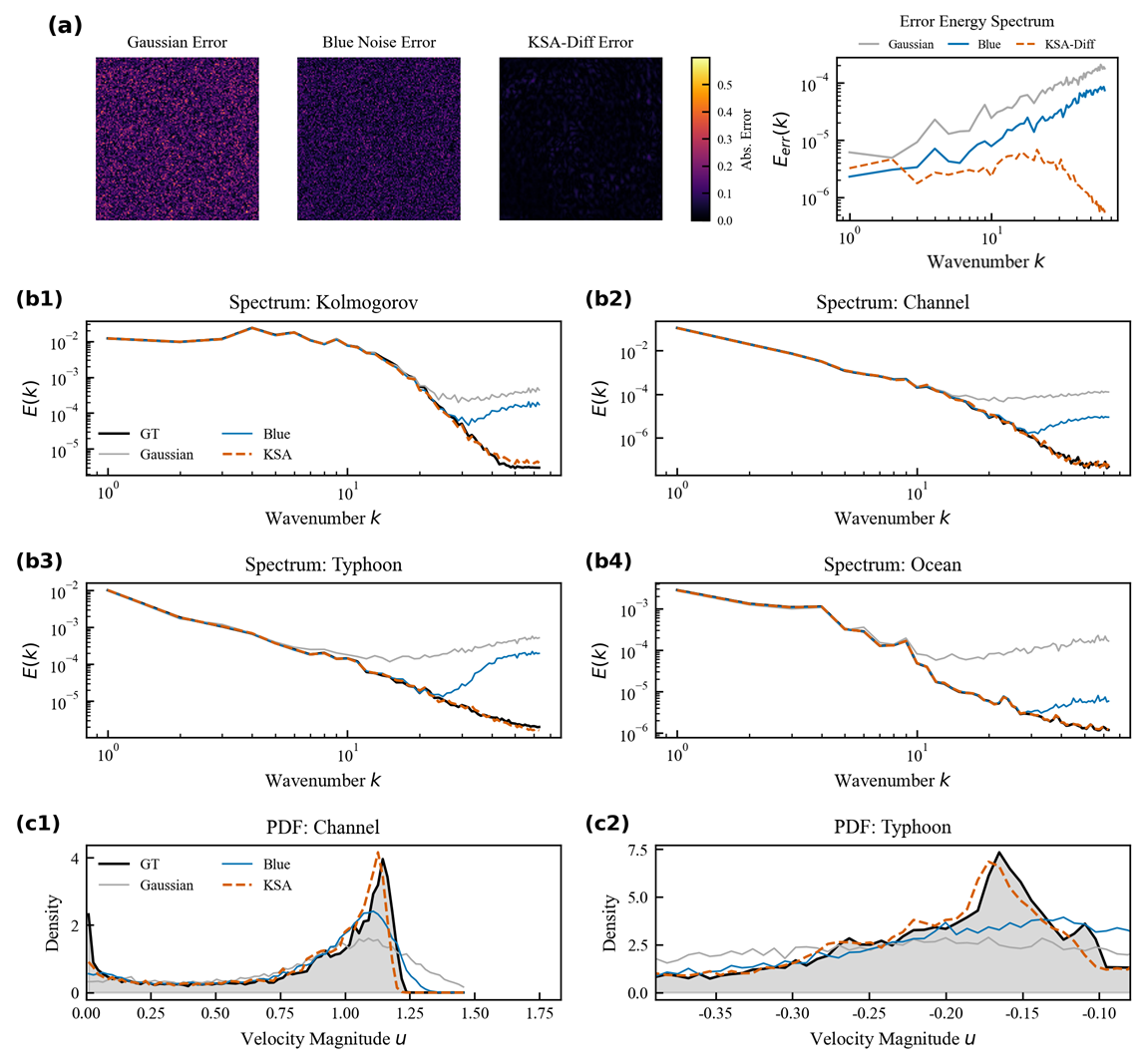}
	\centering%
	\caption{\textbf{Statistical and spectral validation of KSA-Diff across diverse flow regimes.} 
		\textbf{(a)} Spatial distribution of absolute reconstruction errors (left) and corresponding error energy spectrum $E_{err}(k)$ (right) for the typhoon case. 
		\textbf{(b1)--(b4)} Spectral fidelity analysis. Energy spectra $E(k)$ as a function of wavenumber $k$ for the four datasets. 
		\textbf{(c1)--(c2)} Field-value probability density functions.}\label{fig:statistical_validation}
\end{figure}
Beyond pixel-wise accuracy, a physically consistent SR model must preserve the energy spectrum $E(k)$, which characterizes the energy distribution across scales. In the inertial range, turbulence energy typically adheres to the Kolmogorov law, decaying with a characteristic $k^{-5/3}$ power law.

The statistical and spectral validation presented in Fig. \ref{fig:statistical_validation} further corroborates these findings across diverse flow regimes. 
The spatial and spectral distributions of the reconstruction residuals for the typhoon dataset (Fig. \ref{fig:statistical_validation}a) provide insight into the source of this error reduction. The absolute error map for KSA-Diff is visibly the darkest, indicating a near-zero error floor across the spatial domain for the typhoon samples. Furthermore, the corresponding error energy spectrum $E_{err}(k)$ reveals that KSA-Diff maintains substantially lower error energy in the high-frequency region compared to both Gaussian and blue noise baselines. This observation demonstrates that the overall error reduction achieved by KSA-Diff is fundamentally driven by its superior fidelity in recovering small-scale, high-frequency physical details, rather than smoothing over them.

This structural fidelity is directly reflected in the global energy spectrum $E(k)$ (Fig. \ref{fig:statistical_validation}b). Standard noise priors exhibit clear limitations here: Gaussian noise baselines tend to deviate early from the GT in the high-frequency region, indicative of over-smoothing at small scales. While blue noise improves high-wavenumber tracking, it eventually deviates from the ground-truth spectrum as the scale decreases. Conversely, KSA-Diff exhibits exceptional fidelity in tracing the energy cascade across nearly the entire inertial range. This improvement is further quantitatively confirmed by the log-spectral distance (LSD) reported in Table \ref{tab:comparison}. Compared with Gaussian and blue noise, KSA noise consistently yields the lowest LSD, indicating a substantially smaller discrepancy between the reconstructed and ground-truth energy spectra. By explicitly embedding the Kolmogorov law into the noise generation process, KSA-Diff provides a physics-informed inductive bias that suppresses spurious spectral artifacts and ensures that the reconstructed fields remain physically grounded in the frequency domain.

Finally, the probability density functions (PDFs) serve as a sensitive diagnostic for turbulence intermittency and extreme events. Turbulent velocity PDFs are characterized by sharp peaks and heavy tails, representing intense localized features such as shear layers and vortices. As shown in Fig. \ref{fig:statistical_validation}c, KSA-Diff demonstrates a superior capability to track these PDFs compared to Gaussian and blue noise formulations. Standard diffusion models often produce flattened distributions that fail to recover the heavy-tailed statistical extremes of the flow. By contrast, the peaks and slopes of the KSA-Diff-generated fields align closely with the GT, confirming that our method effectively captures the high-frequency intermittent features of the turbulence. This statistical consistency ensures that the model preserves the intrinsic intermittency of the flow field, which is critical for downstream applications such as drag prediction and heat transfer analysis.

\subsection{Spectral bottleneck and filtering analysis}\label{subsec2.3}

Geophysical flows such as typhoons can exhibit both the canonical $k^{-5/3}$ scaling and a steeper $k^{-3}$ spectral regime associated with quasi-geostrophic dynamics. The coexistence of these spectral regimes provides a more stringent test of the proposed noise prior. While the original OpenSimplex-based KSA noise encodes the canonical Kolmogorov $k^{-5/3}$ scaling, its native basis-function spectrum is not sufficiently flexible to capture the steeper $k^{-3}$ regime. Additional spectral adaptation is therefore required when the target field exhibits spectral characteristics beyond those represented by the base KSA prior.

To explicitly correct this spectral mismatch, the frequency-domain filter is 
constructed using the average radial energy spectrum of the training data as 
the target spectrum,
\begin{equation}
	\overline{E}_{\mathrm{train}}(k)
	=
	\frac{1}{N_{\mathrm{train}}}
	\sum_{i=1}^{N_{\mathrm{train}}} E_i(k),
	\label{eq:target_spectrum}
\end{equation}
where $N_{\mathrm{train}}$ is the number of training samples, $E_i(k)$ denotes 
the radially averaged energy spectrum of the $i$-th training sample, and $k$ 
denotes the radial wavenumber. For each KSA realization, the spectral transfer 
function is defined as
\begin{equation}
	H(k)
	=
	\sqrt{
		\frac{\overline{E}_{\mathrm{train}}(k)}
		{\overline{E}_{\mathrm{KSA}}(k)+\epsilon}
	},
	\qquad
	\widehat{\mathbf{L}}_{\mathrm{KSA}}^{\,\mathrm{filt}}(\mathbf{k})
	=
	H(|\mathbf{k}|)
	\widehat{\mathbf{L}}_{\mathrm{KSA}}(\mathbf{k}),
	\label{eq:spectral_filter}
\end{equation}
where $\overline{E}_{\mathrm{KSA}}(k)$ denotes the radially averaged energy spectrum of the 
unfiltered KSA realization. $\mathbf{k}=(k_x,k_y)$ denotes the wavevector in Fourier space and
$k=|\mathbf{k}|$ denotes the corresponding radial wavenumber. 
$\widehat{\mathbf{L}}_{\mathrm{KSA}}(\mathbf{k})$ represents the Fourier transform 
of the original KSA noise field, while 
$\widehat{\mathbf{L}}_{\mathrm{KSA}}^{\,\mathrm{filt}}(\mathbf{k})$ denotes the 
corresponding filtered Fourier coefficients. The transfer function $H(k)$ 
rescales the Fourier amplitudes according to the ratio between the target and 
KSA spectra, and $\epsilon$ is a small positive constant introduced for numerical 
stability. Since spectral energy is proportional to the squared Fourier 
amplitude, the square-root factor converts the desired energy correction into 
the corresponding amplitude correction. Because $H(k)$ is real-valued and 
depends only on the radial wavenumber, the filtering preserves the Fourier phase 
while adjusting the radial spectral energy toward the target spectrum.

\begin{figure}[!htbp]
	\centering
	\includegraphics[width=\linewidth]{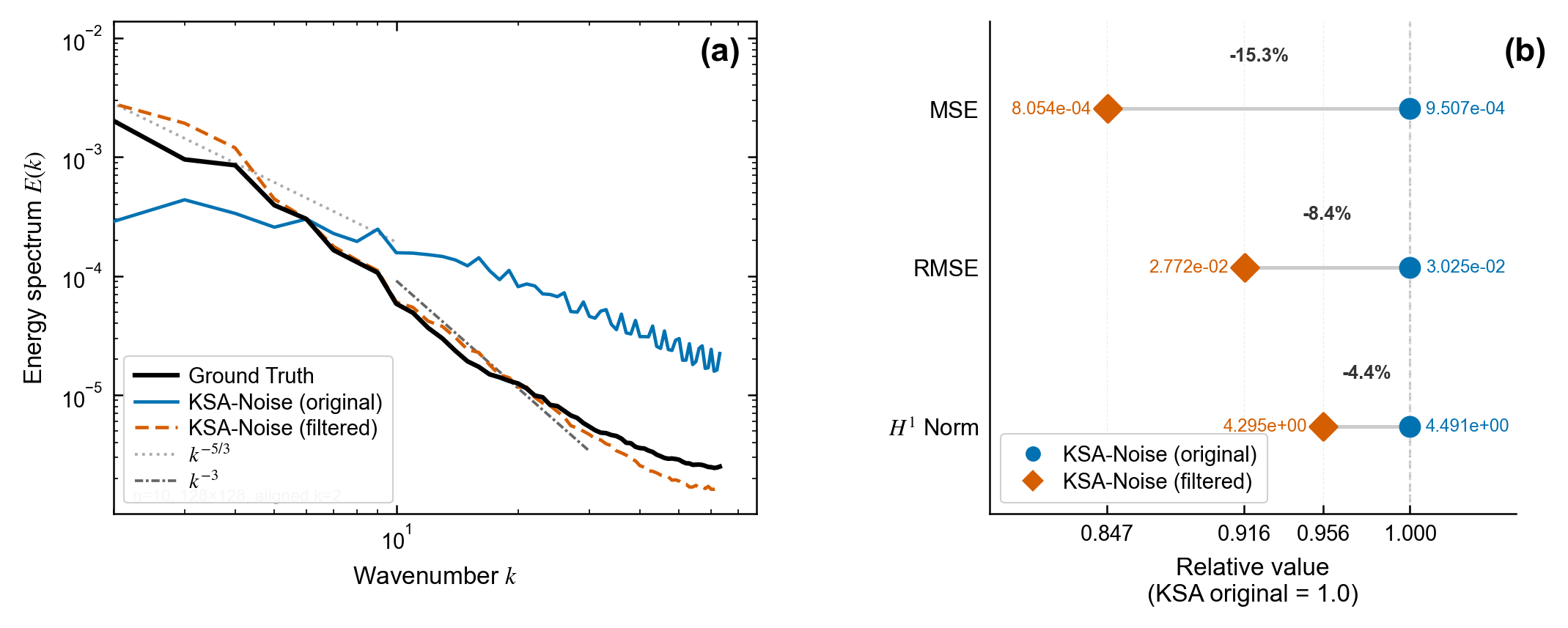}
	\caption{\textbf{Frequency-domain filtering of KSA noise.}
		\textbf{(a)} Radial energy spectra of the original and filtered KSA
		priors with $k^{-5/3}$ and $k^{-3}$ reference slopes.
		\textbf{(b)} MSE, RMSE, and $H^1$ norm values before and after filtering;
		annotations indicate relative changes.}
	\label{fig_ksa_filtered}
\end{figure}

As shown in Fig.~\ref{fig_ksa_filtered}a, the original KSA noise follows the $k^{-5/3}$ trend but deviates from the steeper target spectrum, whereas the filtered KSA noise redistributes energy across wavenumbers to better match the prescribed $k^{-3}$ regime. This frequency-domain adaptation enables KSA-Diff to extend beyond the native spectral behavior of OpenSimplex-based noise and conform to physical systems governed by steeper energy spectra.

Quantitative results summarized in Fig.~\ref{fig_ksa_filtered}b demonstrate
that this spectral alignment directly drives improvements in generative
fidelity, yielding an additional 15\% reduction in MSE and substantial
improvements in the $H^1$ norm. These gains confirm that the spectral
filtering mechanism enhances reconstruction accuracy at both the pixel-wise and the field-smoothness levels, steering the generated
fields toward greater physical consistency.

\subsection{Sparse-observation reconstruction}\label{subsec2.4}

The generalizability of the proposed spectral prior beyond regular-grid super-resolution is further evaluated using a sparse-observation reconstruction setting. Unlike super-resolution tasks, where the conditioning field retains a regular spatial layout, sparse construction provides only a limited set of point-wise observations and therefore imposes a stronger dependence on the learned generative prior. This setting provides
a stringent test of whether KSA noise acts as a physically meaningful
structural prior rather than merely improving interpolation from coarse
grids.

\begin{table}[htbp]
	\centering
	\caption{Quantitative comparison of sparse-observation construction performance at a 10\% sampling ratio. RMSE, gradient norm, $H^1$ norm, SSIM, and LSD are reported for the typhoon dataset. The best results are highlighted in bold.}
	\label{tab:sparse_reconstruction_10}
	\begin{tabular}{lccccc}
		\hline
		Noise Type & RMSE & Gradient Norm & $H^1$ Norm & SSIM & LSD \\ \hline
		Gaussian Noise & 0.0780 & 3.0635 & 10.5678 & 0.7219 & 0.2077 \\ 
		Blue Noise     & 0.0921 & 4.0871 & 12.5519 & 0.4329 & 0.2741 \\ 
		KSA Noise      & \textbf{0.0517} & \textbf{2.5870} & \textbf{7.1904} & \textbf{0.7876} & \textbf{0.0751} \\ \hline
	\end{tabular}
\end{table}

For a ground-truth field $\mathbf{x}_0 \in \mathbb{R}^{H \times W}$, sparse observations were
generated using a binary mask $\mathbf{M}_{\rho} \in \{0,1\}^{H \times W}$ with a fixed
sampling ratio of $\rho = 10\%$:
\begin{equation}
	\mathbf{y}_{\rho} = \mathbf{M}_{\rho} \odot \mathbf{x}_0,
	\label{eq:sparse_observation}
\end{equation}
where $\odot$ denotes element-wise multiplication. The sparse observation
$\mathbf{y}_{\rho}$ and the mask $\mathbf{M}_{\rho}$ were jointly provided as conditional
inputs, allowing the model to distinguish unobserved locations from
physically meaningful zero-valued regions. This evaluation was conducted
on the typhoon dataset, which provides a challenging real-world test case
of geophysical flow-like structures under severe observational sparsity.

Quantitative results are reported in
Table~\ref{tab:sparse_reconstruction_10}. KSA-Diff achieves the strongest
overall performance among the tested noise priors, yielding lower root mean square error (RMSE),
gradient norm, $H^1$ norm, and LSD, together with
higher structural similarity index (SSIM). The improvement in LSD is particularly important in the sparse-observation setting, where, with only 10\% of spatial locations available as conditioning information, accurate spectral recovery must be guided by the learned generative prior rather than relying on local interpolation alone. The lower LSD therefore indicates that KSA noise acts as an effective spectral regularizer, helping KSA-Diff recover the global energy distribution from severely incomplete observations. These results suggest that the Kolmogorov-spectral prior remains effective when the inverse problem is poorly informed.

\begin{figure}[!htbp]
	\centering
	\includegraphics[width=\textwidth]{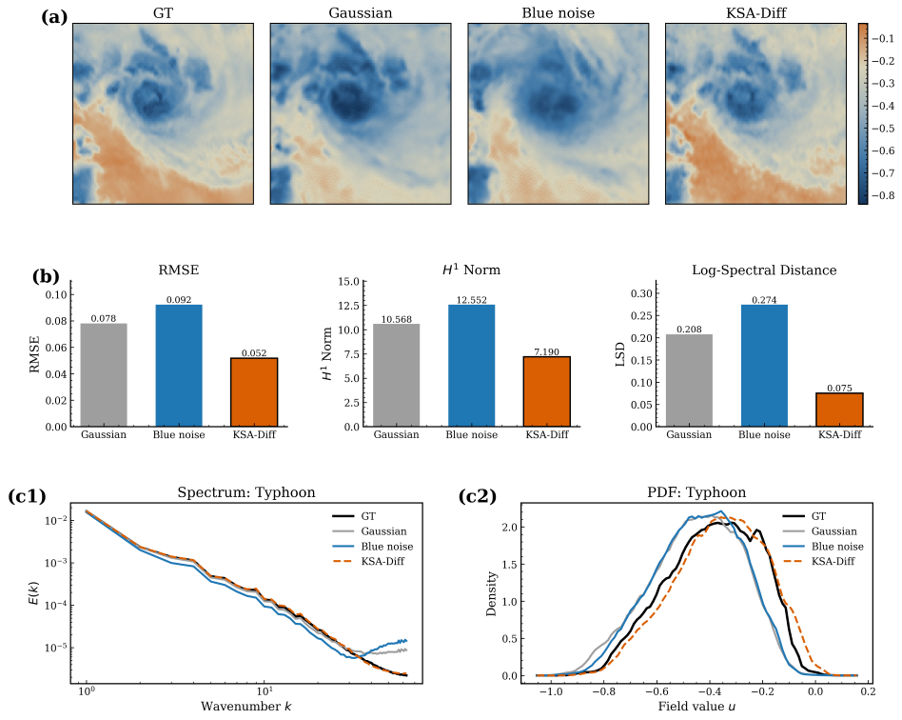}
	\caption{\textbf{Comparison of reconstruction quality on the typhoon dataset under different noise priors.}
		\textbf{(a)} Visual comparison between the GT and reconstructions obtained using Gaussian noise, blue noise, and KSA-Diff.  \textbf{(b)} Quantitative comparison in terms of RMSE, $H^1$ norm, and LSD, showing consistently improved performance for KSA-Diff. \textbf{(c1)} Energy spectra $E(k)$ of the reconstructed fields. \textbf{(c2)} PDFs of the field values.}

	\label{fig:sparse_reconstruction}
\end{figure}

Visual comparisons (Fig.~\ref{fig:sparse_reconstruction}a) are consistent
with Table~\ref{tab:sparse_reconstruction_10}: under 10\% sparse sampling, Gaussian noise produces
over-smoothed reconstructions that fail to recover coherent convective
structures, while blue noise yields a broadly plausible large-scale layout
but with physically inconsistent internal structure. KSA-Diff better
preserves both the large-scale vortical envelope and the organized
multiscale banding. These observations are quantitatively confirmed in
Fig.~\ref{fig:sparse_reconstruction}b--c: KSA-Diff achieves the lowest
RMSE, $H^1$ norm, and LSD, and more faithfully
reproduces both the ground-truth energy spectrum and the target
PDF, demonstrating that KSA noise provides
effective physical regularization under sparse conditioning.

\section{Discussion}\label{sec3}

\textbf{Spectral inductive bias through noise-prior design.}
Natural-image restoration models are commonly evaluated using fidelity metrics 
such as peak signal-to-noise ratio (PSNR) and SSIM, which primarily characterize point-wise and local 
structural agreement with the reference image. However, high reconstruction fidelity in the image domain does not necessarily guarantee spectral fidelity, since minimizing point-wise errors does not 
ensure the recovery of the correct energy distribution across wavenumbers. This distinction is generally less critical for natural-image restoration, 
where perceptual and structural quality are often the primary considerations, 
but is particularly important for turbulent flow fields. Turbulence is 
characterized by scale-dependent statistics, including the energy cascade and 
inertial-range spectral scaling, while its multiscale vortical structures are 
manifested in the spatial domain.

The primary contribution of this work is the design and integration of a physics-informed noise prior---KSA noise---in which the canonical Kolmogorov $k^{-5/3}$ scaling is encoded into the multiscale spectral structure of the noise. This formulation demonstrates that general physical constraints can be embedded into the diffusion prior and serve as effective inductive biases for scientific data reconstruction.
Conventional diffusion formulations typically use spatially uncorrelated Gaussian noise throughout the corruption process. KSA-Diff retains a Gaussian terminal distribution while introducing multiscale spectral structure into the intermediate corruption states. The observed improvements support the effectiveness of this trajectory design as an inductive bias for learning the reverse reconstruction dynamics.

KSA noise introduces a targeted inductive bias that aligns with the multiscale organization and spectral characteristics of turbulent flows.
The quantitative improvements in small-scale structure recovery and the substantial reduction in error norms demonstrate the effectiveness of the spectrally structured prior in guiding the recovery of spatial correlations and multiscale flow features, rather than relying on unstructured randomness. Qualitatively, KSA-Diff reduces the over-smoothing and spectral artifacts 
common in traditional models, successfully recovering the characteristic 
$-5/3$ energy cascade while better reproducing the non-Gaussian statistical characteristics of the flow. This alignment is further supported by the PDF analysis, where KSA-Diff more accurately reproduces the distributional shape of the ground-truth field, including the central peak, whereas Gaussian-driven baselines tend to produce overly smoothed distributions. Collectively, these results indicate that a noise prior aligned with 
the Kolmogorov inertial-range scaling provides an effective inductive bias, 
guiding the generative process toward flow structures with improved spectral 
and statistical fidelity.

\textbf{Spectral bottlenecks and frequency-domain adaptation.}
The analysis reveals a spectral bottleneck associated with the OpenSimplex-based KSA noise prior. While the original noise prior can represent the Kolmogorov $k^{-5/3}$ scaling, its native spectral structure is less effective in capturing steeper regimes, such as the $k^{-3}$ slope often observed in geostrophic turbulence. This limitation arises because the unfiltered OpenSimplex basis has a restricted spectral range: it can reproduce the shallower $k^{-5/3}$ decay but cannot accurately represent the steeper $k^{-3}$ energy spectrum observed in the typhoon case.

Building on the canonical physics-informed prior within the KSA-Diff framework, the spectral filtering mechanism is introduced to improve the spectral compatibility between the noise prior and the target flow field by reshaping the noise in the frequency domain, thereby enabling the prior to better conform to the target energy spectrum.
 The additional 15\% reduction in MSE following this spectral 
alignment indicates that spectral fidelity is not merely a secondary validation 
metric, but a primary driver of generative accuracy.

\textbf{Generalizability across simulated and real-world regimes.}
The robustness of KSA-Diff is evidenced by its consistent performance across
diverse datasets and task settings, ranging from idealized Kolmogorov flow and channel flow simulations to complex real-world observations such as typhoon thermal-infrared imagery and sea surface current speed fields. Quantitatively, the method yields substantial improvements in RMSE, gradient norm, $H^1$ norm, SSIM, LSD and ISE across all evaluated regimes in the super-resolution task, particularly in the reconstruction of small-scale, high-gradient structures. The applicability of KSA-Diff is further evaluated beyond regular-grid super resolution through sparse-observation construction with a 10\% sampling ratio, where its consistent improvements over the baselines suggest that the Kolmogorov-spectral prior provides effective spectral regularization under highly underdetermined observational conditions. 
The fact that a noise prior informed by canonical turbulence scaling consistently improves reconstruction across diverse tasks and data modalities demonstrates the broad applicability and robustness of embedding spectral priors in fluid data generation.
More broadly, the incorporation of KSA noise into the time-varying corruption trajectory demonstrates that the diffusion noise prior can serve as an effective route for embedding implicit structural priors, thereby addressing the challenge of recovering turbulent flow structures without relying solely on computationally expensive physics-based loss functions.

\textbf{Limitations and future outlook.}
Despite the improvements in fidelity, several challenges warrant further 
investigation. Currently, our framework is optimized for 2D 
representations. Extending KSA-Diff to 3D turbulence poses 
non-trivial physical and computational challenges beyond mere engineering 
overhead: in 3D tasks, the energy cascade involves vortex stretching 
mechanisms absent in 2D flows, and the construction of spectrally consistent 
3D OSX lattices requires revisiting the multiscale weighting scheme derived 
here for the planar case.

Furthermore, the present framework is limited to spatial super-resolution and reconstruction of individual flow-field snapshots, and therefore does not explicitly model temporal evolution. Extending KSA-Diff to temporally resolved flow sequences will require a spatiotemporal noise prior that preserves the target spatial energy-spectrum scaling while capturing correlations between successive states. Such an extension would broaden the framework from spatial reconstruction to 
flow-field prediction, enabling the generation of temporally coherent future 
states with improved spectral fidelity.

Taken together, these results establish physics-informed noise-prior design as an effective strategy for physical-field reconstruction with characteristic multiscale spectral structure. Rather than treating the diffusion prior as a generic source of randomness, KSA-Diff demonstrates that its spectral organization can be deliberately designed to influence reconstruction fidelity. This perspective positions the noise prior itself as a meaningful modeling component in scientific diffusion models.

\section{Methodology}\label{sec4}

\subsection{Data and processing}\label{subsec4.1}

\subsubsection{Kolmogorov flow}\label{subsec4.1.1}
Kolmogorov flow is a canonical turbulent system governed by the incompressible Navier--Stokes equations and exhibits nonlinear, chaotic dynamics with multiscale vortical structures. Its flow characteristics vary substantially with the Reynolds number $\mathrm{Re}$ and the external forcing, making it a useful benchmark for evaluating flow-field reconstruction across different turbulent regimes~\cite{li2024nature}. The dataset used in this study is obtained from high-fidelity 2D Kolmogorov-flow simulations. Following the simulation configurations of the original dataset, random Gaussian fields are used as initial conditions, and flow snapshots are collected after the system reaches a statistically stationary state. The simulations cover forcing wavenumbers $k\in\{2,3,\ldots,8\}$ and Reynolds numbers $\mathrm{Re}\in[100,1050]$, where $k$ controls the spatial scale of the external forcing. For the experiments in this study, 600 snapshots are randomly selected across the available forcing and Reynolds-number conditions, with 500 samples used for training and 100 samples reserved for testing. All fields are represented on a $128\times128$ grid for the subsequent reconstruction experiments.

\subsubsection{Channel flow}\label{subsec4.1.2}

Channel flow is a fundamental and well-studied example in fluid mechanics with
broad applications in engineering, exhibiting typical characteristics of wall
turbulence and significant multiscale features. The flow is governed by the
incompressible Navier--Stokes equations with an external forcing term
$\mathbf{f}$ that maintains flow direction and spanwise uniformity, while
turbulence statistics vary only in the wall-normal direction.

The numerical solution employs a Fourier--Galerkin discretization in the
streamwise ($x$) and spanwise ($z$) directions, and a seventh-order B-spline
collocation scheme in the wall-normal ($y$) direction. Time integration uses a
low-storage implicit-explicit scheme, combining a third-order Runge--Kutta method
for the nonlinear terms with a Crank--Nicolson method for the viscous terms. A
time-varying pressure gradient drives the flow to maintain a constant mass flux.
These equations are solved with the POONPACK code developed by Lee and
Moser~\cite{lee2015jfm}, following the formulation of Kim et al.~\cite{kim1987jfm}, in which the Laplacian operator
for wall-normal vorticity and velocity is advanced by time-stepping.

The friction Reynolds number $\mathrm{Re}_{\tau} = u_{\tau}h/\nu$ is set to
180, where $u_{\tau} = (\tau_{\mathrm{w}}/\rho)^{1/2}$ is the friction velocity,
$\tau_{\mathrm{w}}$ is the wall shear stress, $\rho$ is the fluid density, $h$ is
the channel half-height, and $\nu$ is the kinematic viscosity. The computational
domain is $L_x \times L_y \times L_z = 2\pi h \times 2h \times \pi h$,
discretized on a $96 \times 96 \times 96$ Cartesian grid. Data are collected on
a 2D $y$--$z$ slice at $x = \pi h$.

Snapshots are recorded every 8 time steps ($\Delta t = 0.01$), resulting in
3280 frames in total. 600 samples are randomly selected, with 500
samples used for training and 100 for testing; all samples are
subsequently upsampled to $128 \times 128$ resolution via bilinear interpolation.

\subsubsection{Typhoon}\label{subsec4.1.3}
As a geophysical turbulent system, a typhoon sustains an energy cascade spanning 
from the large-scale vortical envelope ($10^3$~km) down to 
mesoscale convective structures ($10$~km), with the associated 
kinetic energy spectrum approximately following a $k^{-3}$ power-law decay 
characteristic of quasi-geostrophic turbulence—a spectral regime steeper than 
the classical Kolmogorov $k^{-5/3}$ inertial-range scaling and therefore a more 
stringent test of the proposed KSA-Diff framework. The Fengyun-4A (FY-4A) satellite is equipped with the Advanced Geostationary Radiation Imager (AGRI), a multispectral instrument with 14 channels, including seven bands spanning the visible, near-infrared, and shortwave infrared (VIS/NIR/SWIR) regions and seven thermal-infrared bands, designed to provide high-spatiotemporal-resolution observations in support of operational meteorology and related research. The thermal-infrared channels are selected for continuous 
daytime monitoring of typhoon cloud systems, as these wavelengths are insensitive 
to solar illumination and thus suitable for all-weather observation. Typhoon 
imagery exhibits distinct multiscale characteristics, capturing both large-scale 
structures and fine-scale variations and offering valuable insights into typhoon 
evolution across different scales.

AGRI performs full-disk scans every 15 minutes in its standard operational mode, 
ensuring the capture of typhoon changes across various temporal scales. The 
thermal-infrared channels have a nominal spatial resolution of 4~km, sufficient 
for tracking the mesoscale structural evolution of tropical cyclones and ideal for 
analyzing their multiscale features. The FY-4A/AGRI data are available through 
official portals, such as the National Satellite Meteorological Center of China 
(\url{https://satellite.nsmc.org.cn/}).

\subsubsection{Sea surface currents}\label{subsec4.1.4}

Sea surface currents exhibit pronounced multiscale turbulent characteristics, with energy-containing motions spanning scales from micrometers to kilometers and encompassing a hierarchy from large-scale circulation to small-scale fluctuations. Such multiscale behavior makes this dataset well suited for super-resolution tasks.

The dataset used in this study is obtained from the northwestern Mediterranean, specifically the Ligurian Sea region. Data acquisition is performed using the HFR-TirLig high-frequency radar (HF radar) network. Measurements are provided on a regular grid with a spatial resolution of $2~\mathrm{km}\times2~\mathrm{km}$, covering latitudes from $43.452^\circ\mathrm{N}$ to $43.740^\circ\mathrm{N}$ and longitudes from $8.825^\circ\mathrm{E}$ to $9.224^\circ\mathrm{E}$. The data are recorded hourly, and measurements from the entire year of 2021 are used, yielding a total of 8760 snapshots. Each grid point contains the horizontal velocity components $u$ and $v$, from which the velocity magnitude is computed. A total of 600 snapshots are randomly selected, with 500 used for training and the remaining 100 reserved for testing. Bilinear interpolation is employed to resize the data to a resolution of $128\times128$.

\subsection{Design principles of physics-informed Noise}\label{subsec4.2}
\subsubsection{Ablation of stochastic priors}\label{subsec4.2.1}
To design a noise prior for turbulent-flow synthesis, candidate priors with distinct intrinsic statistical and structural properties are systematically evaluated for their compatibility with turbulent flow fields. The objective is to clarify how the spectral mismatch between conventional priors and turbulent energy-scaling laws limits energy-spectrum recovery, and to identify the requirements for a noise prior with improved spectral fidelity.

\textbf{Value-Domain Adaptation: Gaussian Mixture and Log-Normal Models.}
To investigate whether matching the value-domain statistics of the target field 
can improve reconstruction performance, the empirical value distribution of the 
training data is first characterized and fitted using Gaussian mixture and 
log-normal models. The fitted distributions are then used to construct the 
corresponding noise priors, such that their marginal distributions approximate 
the value-domain distribution of the training data. This setting is used to 
evaluate whether adapting the noise prior to the statistical distribution of the 
target field in the value domain provides a beneficial inductive bias for the 
diffusion process.

\textbf{Frequency-Domain Adaptation: Spectral Filtering of Gaussian Noise.}
To separately investigate the influence of spectral adaptation, standard Gaussian 
noise is filtered in the frequency domain toward the Kolmogorov $k^{-5/3}$ 
scaling. A frequency-domain transfer function is applied to Gaussian noise using 
the fast Fourier transform (FFT) to reshape its power spectrum while retaining 
Gaussian marginal statistics in the value domain. The resulting 
Kolmogorov-Filtered Gaussian noise therefore provides a controlled setting for 
examining the effect of spectral adaptation without changing the marginal 
distribution of the underlying Gaussian noise.

\begin{table}[htbp]
	\centering
	\caption{Quantitative comparison of different stochastic noise priors on the 
		Kolmogorov flow dataset.}
	\label{tab:prior_ablation}
	\begin{tabular}{lcc}
		\hline
		Noise Prior & RMSE & LSD \\
		\hline
		Gaussian                     & \textbf{0.0584} & 0.4514 \\
		Gaussian Mixture             & 0.0998 & 0.5203 \\
		Log-Normal                   & 0.1556 & 0.5103 \\
		Kolmogorov-Filtered Gaussian & 0.0764 & \textbf{0.2378} \\
		\hline
	\end{tabular}
\end{table}

The quantitative results in Table~\ref{tab:prior_ablation} illustrate the 
different effects of value-domain and spectral adaptation. Standard Gaussian 
noise achieves the lowest RMSE of 0.0584, whereas Gaussian mixture and 
log-normal noise increase the RMSE to 0.0998 and 0.1556, respectively. 
Their LSD values also increase from 0.4514 for Gaussian noise to 0.5203 and 
0.5103, suggesting that modifying the marginal distribution alone does not 
improve reconstruction accuracy or spectral fidelity in the present setting. 
In contrast, Kolmogorov-filtered Gaussian noise substantially reduces the LSD 
to 0.2378, while its RMSE of 0.0764 remains higher than that obtained with 
standard Gaussian noise.

These results indicate that neither value-domain adaptation nor spectral 
adaptation leads to the best performance across both reconstruction and 
spectral metrics. Matching the value distribution of the training data using 
Gaussian mixture or log-normal priors results in increased RMSE and LSD, whereas 
Kolmogorov-filtered Gaussian noise substantially improves spectral agreement but 
does not achieve the reconstruction accuracy of standard Gaussian noise. Together, these results motivate a noise prior that preserves Gaussian-like marginal statistics while incorporating target-compatible spectral structure, balancing reconstruction fidelity and spectral consistency.
Accordingly, KSA noise is constructed using multiscale OpenSimplex basis functions to achieve these two properties. The detailed construction of KSA noise is presented 
in the following section.

\subsubsection{Synthesis of Kolmogorov-spectral adapted noise}\label{subsec4.2.2}

\begin{figure}[!htbp]
	\centering
	\includegraphics[width=\linewidth]{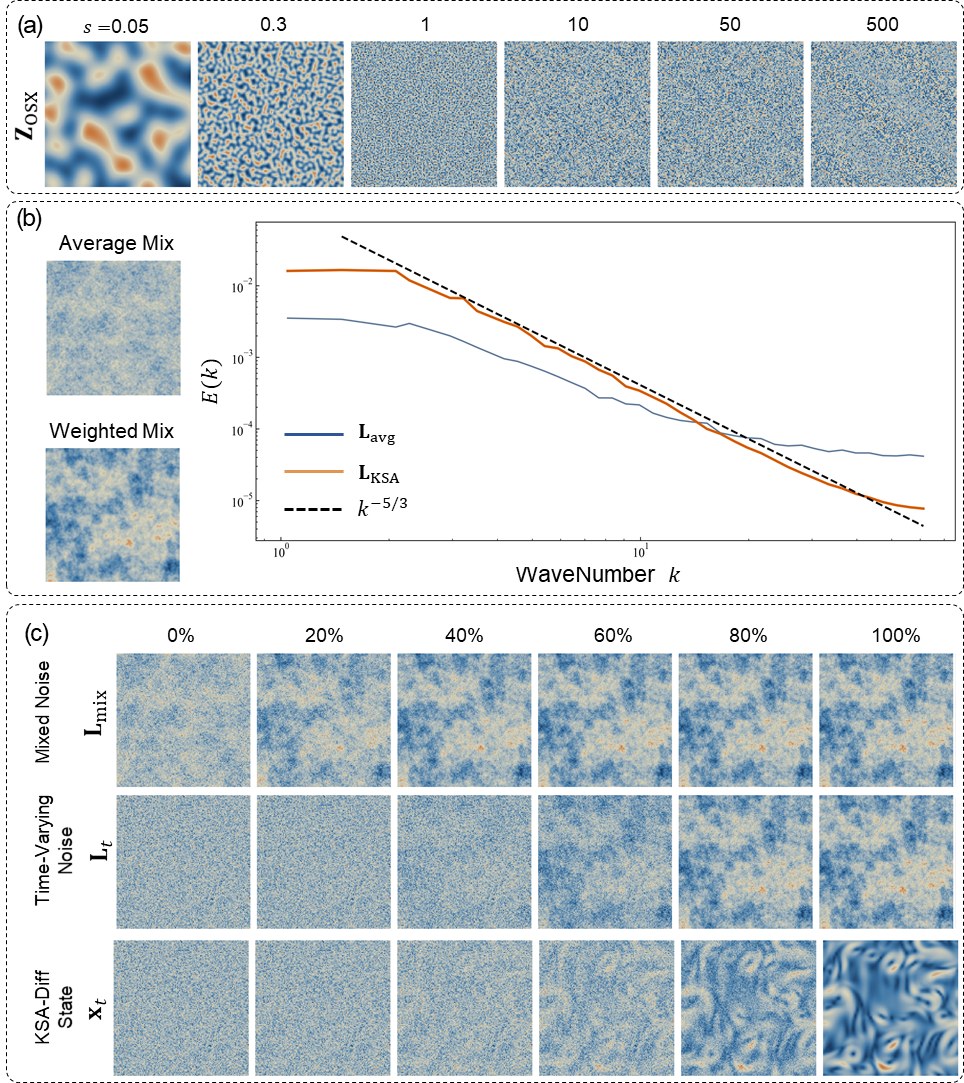}
	\caption{\textbf{Characterization and synthesis of KSA noise for turbulence generation.} 
		\textbf{(a)} Morphological features of OSX noise fields $\mathbf{Z}_{\mathrm{OSX}}$	across representative spatial scales $s$. 
		\textbf{(b)} Spatial and spectral comparison of	$\mathbf{L}_{\mathrm{avg}}$ and $\mathbf{L}_{\mathrm{KSA}}$. 
		\textbf{(c)} Time-varying noise scheduling in KSA-Diff, showing the temporal evolution of $\mathbf{L}_{\mathrm{mix}}$, $\mathbf{L}_t$, and the diffusion state $\mathbf{x}_t$. }
	\label{fig:ksa_noise_mechanics}
\end{figure}

To satisfy the Gaussian value-domain constraint while embedding spectral characteristics, OSX noise is utilized as the underlying stochastic basis.
Unlike traditional Perlin \cite{perlin1985} or Simplex noise \cite{li2010simplex}, 
OpenSimplex is designed to provide smooth, continuous transitions in 
higher-dimensional spaces with significantly reduced grid-aligned artifacts and 
directional bias. Its isotropic properties and inherent spatial smoothness make it a suitable candidate for representing the coherent structures found in turbulent flow fields, where the avoidance of non-physical discontinuities is paramount for generative stability.

The generation of a single-scale OSX field, denoted by $\mathbf{Z}_{\mathrm{OSX}}$, involves constructing a 
simplex-based lattice, assigning pseudo-random gradient vectors to the lattice 
vertices, and applying a smooth interpolation kernel to evaluate the noise value 
at a spatial coordinate $\mathbf{x}$. The characteristic spatial scale of the 
resulting noise field is primarily controlled by the scale parameter $s$. Before 
the coordinates are passed to the OSX basis function, they are rescaled as
\begin{equation}
	\mathbf{x}' = s\,\mathbf{x}.
\end{equation}
Varying $s$ changes the characteristic spatial frequency of the noise field: 
smaller values of $s$ produce broader, low-frequency structures, whereas larger 
values generate finer, high-frequency fluctuations. As illustrated in 
Fig.~\ref{fig:ksa_noise_mechanics}a, this parameterization provides a direct 
mapping between the scale parameter and the characteristic spatial structure of 
the stochastic field.

\textbf{Spectral adaptation via multiscale weighting}

Since turbulence is fundamentally a multiscale phenomenon characterized by an 
energy cascade, a single-scale noise prior is insufficient to capture the 
interactions between different eddy sizes. To represent this continuous spectrum, 
a multiscale basis is constructed by synthesizing $K$ independent OSX layers. 
A geometric progression of scale parameters $s_j$ with a common ratio $r=5/3$ 
is then defined to ensure a smooth transition across the spectral range. This ratio 
reflects the Kolmogorov scaling exponent and enables successive octaves to sample 
the inertial-range energy cascade at physically motivated intervals:

\begin{equation}
	s_j = s_0 r^j, \quad j \in \{0,1,\ldots,K-1\}.
\end{equation}
The unweighted synthesis, termed Average Mixed Noise ($\mathbf{L}_{\mathrm{avg}}$), simply 
averages these layers. However, to strictly adhere to the Kolmogorov 
$E(k)\propto k^{-5/3}$ power law, where $E(k)$ denotes the energy spectrum and 
$k$ the wavenumber, a spectral weighting mechanism is introduced. 
By inversely scaling the amplitude of each octave relative to its spatial frequency, 
the noise spectrum is reshaped to match the physical energy distribution of 
turbulence. The resulting KSA noise 
($\mathbf{L}_{\mathrm{KSA}}$) is defined as:
\begin{equation}
	\mathbf{L}_{\mathrm{KSA}}
	=
	\frac{1}{K}
	\sum_{j=0}^{K-1}
	w_j\,\mathbf{Z}_{\mathrm{OSX}}^{(j)}(s_j),
	\quad
	w_j = \frac{1}{s_j},
\end{equation}
where $K$ denotes the total number of independent OSX layers, $j$ is the layer index, 
$s_j$ is the spatial scale parameter of the $j$-th layer, $w_j$ is the corresponding 
amplitude weight, and $\mathbf{Z}_{\mathrm{OSX}}^{(j)}(s_j)$ denotes the $j$-th 
independent OSX noise matrix generated at spatial scale $s_j$. 
As shown in Fig.~\ref{fig:ksa_noise_mechanics}b, this spectral adaptation 
enables $\mathbf{L}_{\mathrm{KSA}}$ to reproduce the characteristic $-5/3$ 
slope in the radial energy spectrum, thereby providing a spectrally informed 
prior that differs from the flat spectral structure of standard Gaussian noise.

\textbf{Time-varying noise scheduling strategy}

To optimize the diffusion process, a multi-stage time-varying noise scheduling strategy is implemented, with reverse sampling initialized from Gaussian white noise. It is hypothesized that this Gaussian initialization supports broad stochastic exploration at early stages (large $t$), while the increasing relative weight of structured priors in the scheduled noise provides spectral guidance for reconstruction at later stages (small $t$).

A time-dependent noise prior $\mathbf{L}_t$ is defined through a two-level scheduling strategy. At the inner level, the structured mixture $\mathbf{L}_{\mathrm{mix}}$ is formed as a time-varying blend of the unweighted average-mixed noise $\mathbf{L}_{\mathrm{avg}}$ and the spectrally adapted prior $\mathbf{L}_{\mathrm{KSA}}$:
\begin{equation}
	\mathbf{L}_{\mathrm{mix}} = \gamma_t \mathbf{L}_{\mathrm{avg}}
	+ (1 - \gamma_t)\mathbf{L}_{\mathrm{KSA}}.
	\label{eq:lmix}
\end{equation}
At the outer level, the scheduled noise prior $\mathbf{L}_t$ interpolates between Gaussian white noise $\mathbf{L}_{\mathrm{w}}$ and the structured mixture $\mathbf{L}_{\mathrm{mix}}$:
\begin{equation}
	\mathbf{L}_t = \gamma_t \mathbf{L}_{\mathrm{w}} + (1 - \gamma_t)
	\mathbf{L}_{\mathrm{mix}}.
	\label{eq:lt}
\end{equation}
The corresponding diffusion state is then given by
\begin{equation}
	\mathbf{x}_t = (1 - \alpha_t)\mathbf{x}_0 + \alpha_t \mathbf{L}_t,
	\label{eq:state}
\end{equation}
where $\mathbf{x}_t$ is the intermediate noisy state at diffusion step $t$, $\mathbf{x}_0$ is the original clean field, $\alpha_t$ is the noise schedule parameter as a linear function ($\alpha_t=t/T$), and $\gamma_t \in [0,1]$ is a time-varying mixing coefficient satisfying $\gamma_t \to 1$ at early steps and $\gamma_t \to 0$ as denoising completes. Here, $\mathbf{L}_{\mathrm{w}}$, $\mathbf{L}_{\mathrm{mix}}$, $\mathbf{L}_{\mathrm{avg}}$, and $\mathbf{L}_{\mathrm{KSA}}$ denote the Gaussian white noise, structured mixed noise, average-mixed noise, and KSA noise, respectively.

This scheduling mechanism is visualized in Fig.~\ref{fig:ksa_noise_mechanics}c. The first row shows the evolution of $\mathbf{L}_{\mathrm{mix}}$, which gradually shifts from average-mixed noise $\mathbf{L}_{\mathrm{avg}}$ toward the Kolmogorov-spectral prior $\mathbf{L}_{\mathrm{KSA}}$. The second row shows the scheduled noise $\mathbf{L}_t$, which transitions from unstructured Gaussian noise to the structured KSA noise prior as the denoising trajectory progresses. The third row visualizes the corresponding diffusion state $\mathbf{x}_t$, illustrating how the model progressively refines the initial stochastic field into coherent turbulent structures.

Eqs.~\eqref{eq:lmix}--\eqref{eq:state} therefore implement a two-level dynamic scheduling strategy that progressively shifts the generative process from stochastic exploration to spectral consistency. At early denoising steps, the prior is dominated by $\mathbf{L}_{\mathrm{w}}$, preserving broad stochastic exploration of the solution space. As denoising proceeds, the contribution of $\mathbf{L}_{\mathrm{KSA}}$ increases through $\mathbf{L}_{\mathrm{mix}}$, enforcing the Kolmogorov $k^{-5/3}$ energy distribution and steering the reconstruction toward physical consistency. By training the denoising network to reverse this physically informed trajectory, the model learns to refine coherent turbulent structures with spectral guidance from the intermediate corruption states, thereby overcoming the deficiencies of standard Gaussian diffusion priors.

\subsubsection{Generation of blue noise}\label{subsec4.2.3}

Blue noise is a spatially correlated noise pattern characterized by suppressed
low-frequency energy and concentrated high-frequency content. It has been widely
used in image dithering, Monte Carlo rendering, and the redistribution of sampling
or reconstruction errors toward visually less objectionable high frequencies. Following Huang et al.~\cite{huang2024blue}, the blue-noise
baseline is generated through an offline covariance-estimation stage followed by
efficient online sampling.

Specifically, $10{,}000$ reference blue-noise masks are first
generated by simulated annealing. After vectorizing the masks, their empirical
pixel-wise covariance matrix $\boldsymbol{\Sigma}_{\mathrm{BN}}$ is estimated.
A Cholesky factorization is then performed:
\begin{equation}
	\boldsymbol{\Sigma}_{\mathrm{BN}}
	=
	\mathbf{C}_{\mathrm{BN}}
	\mathbf{C}_{\mathrm{BN}}^{\mathsf{T}},
	\label{eq:blue_cholesky}
\end{equation}
where $\mathbf{C}_{\mathrm{BN}}$ is the lower-triangular Cholesky
factor. During training and sampling, a standard Gaussian noise sample
$\boldsymbol{\epsilon}\sim\mathcal{N}(\mathbf{0},\mathbf{I})$ is
transformed as
\begin{equation}
	\boldsymbol{\epsilon}_{\mathrm{BN}}
	=
	\mathbf{C}_{\mathrm{BN}}\boldsymbol{\epsilon},
	\label{eq:blue_noise_generation}
\end{equation}
where $\boldsymbol{\epsilon}_{\mathrm{BN}}$ denotes the resulting
Gaussian blue-noise sample, which is reshaped to the spatial noise field
$\mathbf{L}_{\mathrm{BN}}$ used in the diffusion process.
Its spatial covariance matches $\boldsymbol{\Sigma}_{\mathrm{BN}}$, thereby
preserving the characteristic spectral behavior of the reference blue-noise
masks. For high-resolution fields, the factorization is precomputed at a lower
resolution (e.g., $64\times64$), and the generated masks are padded or tiled to
the target size, avoiding the prohibitive cost of directly factorizing a
full-resolution covariance matrix.

\subsection{Time-varying noise diffusion framework}
\label{subsec4.3}

Based on the time-varying structured noise introduced in
Section~\ref{subsec4.2.2}, a deterministic diffusion framework is constructed in
which both the data--noise interpolation and the noise composition evolve
with the diffusion step. In contrast to a fixed-noise interpolation path,
the structured prior $\mathbf{L}_t$ varies according to the scheduling
coefficient $\gamma_t$. Therefore, the reverse transition must account not
only for the displacement from the current noisy state toward the clean
target, but also for the change in the noise prior itself.

Starting from the forward state defined in Eq.~\eqref{eq:state}, the exact
difference between two consecutive states can be written as
\begin{equation}
	\begin{aligned}
		\mathbf{x}_{t-1}-\mathbf{x}_t
		={}&
		(\alpha_t-\alpha_{t-1})
		(\mathbf{x}_0-\mathbf{L}_t)
		+
		(\gamma_t-\gamma_{t-1})
		\alpha_{t-1}\mathbf{Q}_t,
		\\
		\mathbf{Q}_t
		={}&
		-\mathbf{L}_{\mathrm{w}}
		+
		(\gamma_t+\gamma_{t-1}-1)\mathbf{L}_{\mathrm{avg}}
		+
		(2-\gamma_t-\gamma_{t-1})\mathbf{L}_{\mathrm{KSA}} .
	\end{aligned}
	\label{eq:timevarying_reverse}
\end{equation}
Here, the first term represents the data-directed residual from the
current structured-noise state toward the clean target, whereas the second
term compensates for the deterministic evolution of the noise composition
between adjacent diffusion steps.

Accordingly, the denoising network is designed with two output components.
Rather than predicting Gaussian noise or a terminal residual
$\mathbf{x}_0-\mathbf{L}_T$, the first component predicts the instantaneous
residual $\mathbf{x}_0-\mathbf{L}_t$, while the second predicts the
time-varying noise correction $\alpha_{t-1}\mathbf{Q}_t$. For conditional
flow-field reconstruction, the network receives the intermediate state
$\mathbf{x}_t$, the conditional observation $\mathbf{x}_c$, and the
diffusion level $\alpha_t$. The training objective is
\begin{equation}
	\begin{aligned}
		\mathcal{L}
		={}&
		\mathbb{E}
		\left[
		\left\|
		f_{\theta}^{(1)}(\mathbf{x}_t,\mathbf{x}_c,\alpha_t)
		-
		(\mathbf{x}_0-\mathbf{L}_t)
		\right\|_2^2
		\right]
		\\
		&+
		\lambda_t
		\mathbb{E}
		\left[
		\left\|
		f_{\theta}^{(2)}(\mathbf{x}_t,\mathbf{x}_c,\alpha_t)
		-
		\alpha_{t-1}\mathbf{Q}_t
		\right\|_2^2
		\right],
		\qquad
		\lambda_t
		=
		\frac{\gamma_t-\gamma_{t-1}}
		{\alpha_t-\alpha_{t-1}} .
	\end{aligned}
	\label{eq:timevarying_loss}
\end{equation}
The weighting factor $\lambda_t$ balances the correction associated with
the evolution of the structured-noise schedule relative to the primary
data-directed residual.

During inference, the reverse process is deterministic and does not require
the injection of additional random noise at intermediate steps. Starting
from the terminal noisy state, the reconstruction is updated as
\begin{equation}
	\mathbf{x}_{t-1}
	=
	\mathbf{x}_t
	+
	(\alpha_t-\alpha_{t-1})
	f_{\theta}^{(1)}(\mathbf{x}_t,\mathbf{x}_c,\alpha_t)
	+
	(\gamma_t-\gamma_{t-1})
	f_{\theta}^{(2)}(\mathbf{x}_t,\mathbf{x}_c,\alpha_t).
	\label{eq:timevarying_sampling}
\end{equation}
This formulation makes the training and sampling procedures explicitly
consistent with the prescribed time-varying forward trajectory. If the two
network outputs exactly recover their respective training targets,
Eq.~\eqref{eq:timevarying_sampling} reduces to the exact displacement in
Eq.~\eqref{eq:timevarying_reverse}, and therefore recovers the state
$\mathbf{x}_{t-1}$ defined by the same forward trajectory at the preceding
diffusion step. The proposed framework thus separates the reverse dynamics
into a data-directed reconstruction component and a structured-noise
evolution component, allowing the KSA prior to vary continuously throughout
the diffusion process while maintaining a deterministic and mathematically
consistent sampling path.

\subsection{Evaluation metrics}\label{subsec4.4}

To comprehensively evaluate how faithfully the generated fields reproduce the underlying physical structure of turbulent flows, a set of complementary spatial-domain and spectral-domain metrics is employed. RMSE, gradient norm, and $H^1$ norm 
quantify reconstruction accuracy and physical consistency in the spatial domain. 
LSD is used to quantify the discrepancy between 
reconstructed and ground-truth energy spectra, whereas ISE evaluates the recovery of the third-order asymmetry of field increments, providing a measure of turbulent intermittency and non-Gaussian structure. 
For a GT field $\mathbf{y}$ and 
a reconstructed field $\hat{\mathbf{y}}$ containing $N$ discrete points, the metrics are 
defined as follows. Here, $y_i=\mathbf{y}(\mathbf{x}_i)$ and 
$\hat{y}_i=\hat{\mathbf{y}}(\mathbf{x}_i)$ denote the scalar values of the 
ground-truth and reconstructed fields at the $i$-th grid point $\mathbf{x}_i$, 
respectively, and $\mathbf{e}=\mathbf{y}-\hat{\mathbf{y}}$ denotes the reconstruction 
error field.

\textbf{Root mean square error (RMSE):}

\begin{equation}
	\mathrm{RMSE}
	=
	\left[
	\frac{1}{N}
	\sum_{i=1}^{N}
	\left(
	y_i-\hat{y}_i
	\right)^2
	\right]^{1/2}
	=
	\frac{1}{\sqrt{N}}
	\left\|
	\mathbf{e}
	\right\|_2 .
	\label{eq}
\end{equation}
RMSE quantifies the average point-wise deviation between the reconstructed and ground-truth fields, providing a measure of the overall reconstruction accuracy in the value domain.

\textbf{Gradient norm:}
\begin{equation}
	\left\lVert \nabla \mathbf{e} \right\rVert_{2}
	=
	\left[
	\sum_{i=1}^{N}
	\left\lVert
	\nabla \mathbf{y}(\mathbf{x}_i)
	-
	\nabla \hat{\mathbf{y}}(\mathbf{x}_i)
	\right\rVert_{2}^{2}
	\right]^{1/2}.
	\label{eq:gradient_norm}
\end{equation}
The gradient norm quantifies the spatial gradient of the error field, capturing 
local discrepancies in the rate of field variation. For turbulent flows, it acts 
as a critical proxy for assessing the recovery of sharp high-frequency 
fluctuations, intense shear layers, and small-scale vorticity.

\textbf{$H^1$ norm:}

\begin{equation}
	\left\|\mathbf{e}\right\|_{H^1}
	=
	\left[
	\sum_{i=1}^{N}
	\left(
	\left(y_i-\hat{y}_i\right)^2
	+
	\left\|
	\nabla \mathbf{y}(\mathbf{x}_i)
	-
	\nabla \hat{\mathbf{y}}(\mathbf{x}_i)
	\right\|_2^2
	\right)
	\right]^{1/2}.
	\label{eq:h1_norm}
\end{equation}
The $H^1$ norm jointly measures discrepancies in field values and spatial gradients, thereby evaluating both point-wise reconstruction accuracy and the agreement of local spatial variations between the reconstructed and ground-truth fields. Lower values indicate closer consistency in field values and gradient structure, making this metric sensitive to errors in sharp transitions and small-scale features.

\textbf{Structural similarity index (SSIM):}
In addition to error norms, SSIM is reported as an auxiliary structural metric to evaluate the morphological and structural consistency between reconstructed and ground-truth fields.
Although SSIM is not a physical conservation metric, it 
provides a useful diagnostic for assessing whether coherent spatial patterns, 
such as vortices and large-scale flow structures, are preserved.

\textbf{Log-spectral distance (LSD):}
To quantify spectral fidelity, LSD is defined as the mean absolute difference
between the base-10 logarithms of the reconstructed and ground-truth spectra:
\begin{equation}
	\mathrm{LSD}
	=
	\frac{1}{N_k}
	\sum_{\ell=1}^{N_k}
	\left|
	\log_{10}\left(\widetilde{E}_{\mathrm{GT}}(k_{\ell})\right)
	-
	\log_{10}\left(\widetilde{E}_{\mathrm{rec}}(k_{\ell})\right)
	\right|,
	\label{eq:lsd}
\end{equation}

where $N_k$ is the number of discrete wavenumber bins, $k_{\ell}$ is the 
$\ell$-th wavenumber bin, and $E_{\mathrm{GT}}(k_{\ell})$ and 
$E_{\mathrm{rec}}(k_{\ell})$ are the ground-truth and reconstructed energy spectra 
at $k_{\ell}$. The logarithmic form emphasizes relative deviations 
across scales and is therefore more appropriate for turbulent spectra spanning 
several orders of magnitude.

\textbf{Increment skewness error (ISE):}
To assess high-order statistical consistency, the skewness error of field increments is further computed:
\begin{equation}
	\begin{aligned}
		\Delta_{\mathbf{r}}\mathbf{y}(\mathbf{x})
		&=
		\mathbf{y}(\mathbf{x}+\mathbf{r})
		-
		\mathbf{y}(\mathbf{x}),\\
		\Delta_{\mathbf{r}}\hat{\mathbf{y}}(\mathbf{x})
		&=
		\hat{\mathbf{y}}(\mathbf{x}+\mathbf{r})
		-
		\hat{\mathbf{y}}(\mathbf{x}),\\
		\mathrm{ISE}
		&=
		\frac{1}{|\mathcal{R}|}
		\sum_{\mathbf{r}\in\mathcal{R}}
		\left|
		\operatorname{Skew}
		\left(
		\Delta_{\mathbf{r}}\hat{\mathbf{y}}
		\right)
		-
		\operatorname{Skew}
		\left(
		\Delta_{\mathbf{r}}\mathbf{y}
		\right)
		\right|.
	\end{aligned}
	\label{eq:inc_skew_err}
\end{equation}

Here, $\mathbf{r}$ denotes a displacement vector, and $\mathcal{R}$ is the set of evaluated displacement vectors. The operator $\operatorname{Skew}(\cdot)$ denotes the skewness of the corresponding increment distribution, evaluated over all spatial locations for a given displacement vector $\mathbf{r}$. As a third-order statistic, ISE is sensitive to asymmetry in the increment distribution and therefore provides a measure of intermittent coherent structures and non-Gaussian fluctuations; lower 
values therefore indicate better preservation of the high-order statistical 
signatures of turbulent dynamics.
\subsection{Training setup}\label{subsec4.5}

All models were implemented using the same U-Net backbone and training
configuration, with only the noise prior varied among different experiments.
For conditional reconstruction, the intermediate diffusion state
$\mathbf{x}_t$ and the conditional observation $\mathbf{x}_c$ were concatenated
along the channel dimension and jointly provided to the network. The main
architecture and training hyperparameters are summarized in
Table~\ref{tab:training_setup}.

\begin{table*}[t]
	\centering
	\caption{Network architecture and training hyperparameters used in the experiments.}
	\label{tab:training_setup}
	\small
	\setlength{\tabcolsep}{6pt}
	\renewcommand{\arraystretch}{1.12}
	
	\begin{tabular}{@{}p{0.20\textwidth}p{0.40\textwidth}p{0.30\textwidth}@{}}
		\toprule
		\textbf{Category} & \textbf{Parameter} & \textbf{Value} \\
		\midrule
		
		Architecture
		& Backbone
		& U-Net 2D Model  \\
		
		& Input resolution
		& $128\times128$ \\
		
		& Input/output channels
		& $2/2$ \\
		
		& Feature dimensions
		& $(128,128,128,256,256,512,512)$ \\
		
		& Activation function
		& SiLU \\

		\midrule
		
		Diffusion process
		& Number of diffusion steps ($T$)
		& $1000$ \\
		
		& Interpolation schedule
		& Linear, $\alpha_t=t/T$ \\
		
		& Noise-transition schedule
		& Sigmoid \\
		
		& Sigmoid parameter
		& $0.2$ \\
		\midrule
		
		Optimization
		& Optimizer
		& AdamW \\
		
		& Learning rate
		& $1\times10^{-4}$ \\
		
		& Batch size
		& $32$ \\
		
		& Training epochs
		& $1000$ \\
		
		& Gradient clipping
		& Maximum norm of $1.0$ \\
		
		& Data augmentation
		& Random horizontal flipping ($p=0.5$) \\
		
		\bottomrule
	\end{tabular}
\end{table*}

\section*{Declarations}
	
\noindent\textbf{Competing interests} 

The authors declare no competing interests.

\noindent\textbf{Data availability}

The datasets used in this study comprise two numerically simulated flow datasets 
and two observational datasets. The Kolmogorov flow dataset was adopted from the dataset described in Ref.~\cite{li2024nature}, whereas the channel flow dataset was generated using the numerical simulation procedure described in the Methods.
The Fengyun-4A Advanced Geostationary Radiation Imager (FY-4A/AGRI) data are 
available from the National Satellite Meteorological Center of China 
(\url{https://satellite.nsmc.org.cn/}). The sea surface current data were obtained 
from the HFR-TirLig high-frequency radar network in the Ligurian Sea. The processed 
datasets used for model training and evaluation are available from the corresponding 
author upon reasonable request.

\noindent\textbf{Code availability}

The source code for KSA-Diff, including code for numerical data processing, KSA-noise generation, diffusion-model training and evaluation, is available on GitHub at: 
\url{https://github.com/tyxbarry/KSA-Diff}. The processed datasets and trained model 
checkpoints are not included in the repository because of file-size limitations 
but are available from the corresponding author upon reasonable request.

\noindent\textbf{Author contributions}

Yixuan Tong developed the methodology, performed the experiments, analyzed the results, prepared the figures and wrote the original manuscript. Dong Xu, Andrea Mazzino and Jinhan Xie contributed to methodological discussions and provided suggestions on the development of the approach. Xuerui Mao supervised the project, provided overall guidance and contributed to the interpretation of the results. Wanxiu Teng and Hui Li contributed to the revision and editing of the manuscript. All authors reviewed and approved the final manuscript.

\bibliography{sn-bibliography}

\end{document}